\documentclass[
 reprint,
  superscriptaddress,
 amsmath,amssymb,amsfonts,
 aps,
 prl,
 floatfix,
 longbibliography
]{revtex4-2}
\usepackage{comment}
\usepackage[utf8]{inputenc}
\usepackage[pdftex]{graphicx} \graphicspath{{}}
\usepackage{float} \usepackage{color}
\usepackage[pdftex,colorlinks=true]{hyperref}
\usepackage{subfigure}
\usepackage{bm}
\usepackage{physics}
\usepackage{lineno}
\hypersetup{
  colorlinks=true,
  linkcolor=blue,
  citecolor = blue,
  urlcolor=blue,
}
\usepackage{siunitx}

\usepackage{tikz}
\usetikzlibrary{arrows, arrows.meta}
\usepackage[T1]{fontenc}

\usepackage[dvipsnames]{xcolor}

\usepackage{tikz}
\definecolor{lime}{HTML}{A6CE39}
\DeclareRobustCommand{\orcidicon}{
    \begin{tikzpicture}
    \draw[lime, fill=lime] (0,0) 
    circle [radius=0.13] 
    node[white] {{\fontfamily{qag}\selectfont\tiny ID}};
    \draw[white, fill=white] (-0.0625,0.095) 
    circle [radius=0.007];
    \end{tikzpicture}
    \hspace{-2mm}}

\newcommand{\orcidRL}{\href{https://orcid.org/0000-0003-3877-8478}{\orcidicon}}
\newcommand{\orcidLS}{\href{https://orcid.org/0000-0001-7652-9574}{\orcidicon}}
\newcommand{\orcidHH}{\href{https://orcid.org/0009-0008-2584-6623}{\orcidicon}}
\newcommand{\orcidDS}{\href{https://orcid.org/0000-0001-5489-0772}{\orcidicon}}

\usepackage{blindtext}

\usepackage{enumitem}
\newcommand{\be}{\begin{equation}}
\newcommand{\ee}{\end{equation}}

\definecolor{bluedarkRL}{rgb}{0,0.3,0.79}

\newif\ifshowremoved\showremovedtrue
\definecolor{remcol}{RGB}{190,0,150}

\begin{document}

\title{Spontaneous Chiral Spin Spirals from Nonlocal Exchange in Binary Dipolar Condensates}

\author{Daniel Scheiermann\orcidDS}
\affiliation{Institut f\"ur Theoretische Physik, Leibniz Universit\"at Hannover, Appelstr. 2, 30167 Hannover, Germany}

\author{Hoshu Hiyane\orcidHH}
\affiliation{Institut f\"ur Theoretische Physik, Leibniz Universit\"at Hannover, Appelstr. 2, 30167 Hannover, Germany}

\author{Raphael Lopes\orcidRL}
\affiliation{Laboratoire Kastler Brossel, Coll\`ege de France, CNRS, ENS-Universit\'e PSL, Sorbonne Universit\'e, 11 Place Marcelin Berthelot, 75005 Paris, France}

\author{Luis Santos\orcidLS}
\affiliation{Institut f\"ur Theoretische Physik, Leibniz Universit\"at Hannover, Appelstr. 2, 30167 Hannover, Germany}

\date{\today}

\begin{abstract}
Recent experiments on the suppression of dipolar relaxation in magnetic atoms have opened access to many-body physics in Zeeman-state mixtures. Two adjacent Zeeman states form a distinctive binary condensate in which nonlocal dipolar exchange couples the relative phase at different positions while conserving each component population. In dense elongated condensates, we show that exchange drives a spontaneous winding of the relative phase, forming an XY-spin spiral with two degenerate chiralities. Although residual relaxation hinders direct ground-state preparation, we demonstrate that a Rabi protocol starting from a stable maximally stretched condensate generates chiral spiral domains within the mixture lifetime which may be probed by dispersive imaging, providing a realistic route to observing spontaneous chiral spin order in binary dipolar mixtures.
\end{abstract}
\maketitle



Strongly dipolar Bose gases provide a versatile platform for quantum many-body physics driven by long-range anisotropic interactions~\cite{Lahaye2009}. Their interplay with contact interactions and quantum fluctuations yields self-bound droplets~\cite{Kadau2016,FerrierBarbut2016,Schmitt2016,Chomaz2016} and supersolid phases combining density modulation with global phase coherence~\cite{Tanzi2019,Bottcher2019,Chomaz2019}. Binary dipolar condensates enrich this phenomenology with miscible and immiscible droplets and binary supersolids~\cite{Bisset2021,Bland2022,Kirkby2024,Scheiermann2025}. Following the realization of Er--Dy mixtures~\cite{Trautmann2018}, recent experiments on $^{162}\mathrm{Dy}$--$^{164}\mathrm{Dy}$ mixtures demonstrated tunable interspecies interactions and control over miscibility and spatial configurations~\cite{Duerbeck2026,Nie2026}.

A qualitatively different regime arises in binary mixtures of adjacent Zeeman states of the same dipolar species, where elastic dipolar exchange couples the internal states of two atoms while conserving each component population. The dipole-dipole interaction also causes dipolar relaxation, releasing Zeeman energy into relative motion and expelling atoms~\cite{Hensler2003}. The relaxation rate relative to the exchange energy grows with the dipole moment; in strongly magnetic atoms it can deplete the excited Zeeman state before exchange-driven order develops. Following demonstrations of relaxation suppression in Cr and confined Dy gases~\cite{Pasquiou2010,Pasquiou2011,Barral2024}, recent experiments stabilized a mixture of the two lowest Zeeman states of $^{162}\mathrm{Dy}$ through destructive interference between inelastic scattering pathways~\cite{Lecomte2025}. These advances open access to nonlocal exchange in strongly dipolar binary condensates, within a finite lifetime set by residual relaxation.

Nonlocal dipolar exchange changes a basic property of binary
condensates. In conventional mixtures, density-density interactions
are independent of the relative phase, and kinetic energy favors
spatially uniform phases in the absence of imposed flow or gauge
fields. Even local exchange between two internal states reduces
to a phase-independent density coupling. Nonlocal exchange,
however, couples the relative phase at distinct points, allowing
spontaneous spatial phase ordering while conserving both component
populations. Dipolar interactions are known to induce magnetic
textures, including helices, in spinor condensates~\cite{Takahashi2007,Vengalattore2008,Huhtamaki2010,Kawaguchi2010,LiSaito2024},
where spin-changing collisions couple Zeeman populations.
Experimentally, helices imprinted with a magnetic-field gradient
in a spin-$1$ condensate were found to dissolve into short-range
modulated textures~\cite{Vengalattore2008}, and to our knowledge
a dipolar helical ground state has not been observed.
Here, in contrast, the spiral emerges within a
population-conserving binary mixture, as a winding of the
relative phase of two superfluids. This provides a minimal
realization of interaction-driven chiral XY order, in which
nonlocal exchange competes with superfluid phase stiffness.

In this Letter, we show that nonlocal dipolar exchange can
spontaneously stabilize a finite-wave-vector relative phase
in dense elongated binary condensates. The phase winds
approximately linearly along the cloud, forming an XY-spin
spiral with two degenerate chiralities, while the bulk composition
remains nearly uniform. Quantum droplets provide a natural
realization, but self-binding is not essential. Moreover, exchange
locks the relative phases and chiralities of spatially separated
droplets even without density overlap. Crucially, the
experimentally achieved suppression of relaxation enables the
formation of spiral domains despite residual losses.
A Rabi ramp starting from a stable maximally stretched condensate
populates the adjacent Zeeman state, allowing chiral spiral
domains to develop within a few milliseconds. Dispersive imaging
of polarization rotation and ellipticity can reveal the
spin pattern and its chirality. Our results provide an
experimentally realistic route to spontaneous chiral phase
ordering in binary dipolar superfluids.


\begin{figure*}[t!]
\centering
\includegraphics[width=0.82\textwidth]{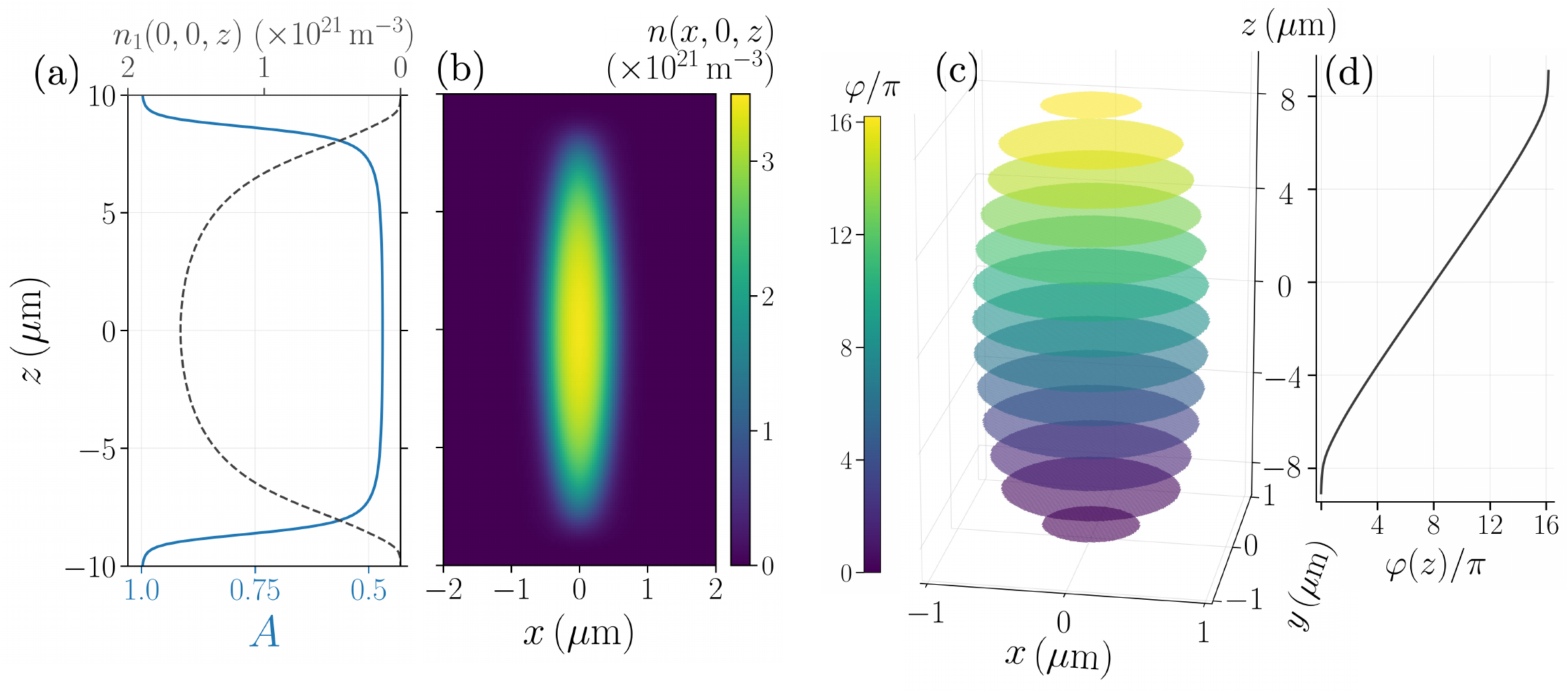}
\caption{Ground-state density and relative phase of the $m_1=-8$, $m_2=-7$ Dy mixture for $N_1=N_2=15000$, $a_{11}=136a_0$, $a_{12}=40a_0$, $a_{22}=110a_0$, and $\omega_{x,y,z}/2\pi=(30,60,30)\,$Hz.
(a) Axial density of component 1 (dashed line, gray axis) and composition $A=n_1/(n_1+n_2)$, with $n_{1,2}=n_{1,2}(0,0,z)$.
(b) Total density at $y=0$.
(c) Relative phase, shown where the density is sufficiently large.
(d) Axial relative phase. The results have been obtained by means of imaginary time evolution of the coupled equations~\eqref{eq:egpe1} and~\eqref{eq:egpe2} starting with initial random wavefunctions.}
\label{fig:1}
\end{figure*}



\paragraph{Model.--}
We consider a binary mixture of adjacent Zeeman states,
$\{|m_1=m\rangle,|m_2=m+1\rangle\}$, of the same dipolar species,
focusing on $^{162}\mathrm{Dy}$ with $m_1=-8$ (maximally stretched)
and $m_2=-7$. 
As demonstrated experimentally~\cite{Lecomte2025},
a light-induced nonlinear Zeeman shift isolates these two states
from the remaining spin manifold, realizing a binary
mixture.
Motivated by the demonstrated
suppression of dipolar relaxation in this mixture~\cite{Lecomte2025},
we neglect relaxation in the stationary-state analysis but include
it in the dynamical simulations.

Before turning to the formalism, we give a simple picture of the exchange term. Exchange swaps
the internal states of spatially separated atoms,
$\ket{m_1}_{\mathbf r}\ket{m_2}_{\mathbf r'}\to\ket{m_2}_{\mathbf r}\ket{m_1}_{\mathbf r'}$,
conserving both populations and Zeeman energy without an external
coupling field. In a condensate, these processes add coherently.
The two components define a local transverse pseudospin, whose
amplitude is set by the densities and whose orientation is
given by the relative phase. Exchange corresponds to the dipolar
interaction between these transverse spins averaged over their
common Larmor precession, and depends only on their relative
orientation. Spins separated perpendicular (parallel) to the magnetic field
$\mathbf B$ favor parallel (antiparallel) alignment, whereas kinetic
energy favors a uniform phase. As shown below, this competition
drives a relative-phase winding along $\mathbf B$ with a well-defined
pitch, while the phase remains nearly uniform transversely.

Within the extended Gross--Pitaevskii framework~\cite{Bisset2021, SM},
the system obeys
\begin{align}
i\hbar\partial_t\psi_1(\mathbf r)
={}&
\Big[
\hat H_0+g_{11}n_1+g_{12}n_2
+d^2\Phi_{\rm zz}
+\mu_1^{\rm LHY}
\Big]\psi_1
\nonumber\\
&+d^2\Phi_{\rm ex}\psi_2 ,
\label{eq:egpe1}\\[1mm]
i\hbar\partial_t\psi_2(\mathbf r)
={}&
\Big[
\hat H_0+g_{22}n_2+g_{12}n_1
+\frac{m_2}{m_1}d^2\Phi_{\rm zz}
+\mu_2^{\rm LHY}
\Big]\psi_2
\nonumber\\
&+d^2\Phi_{\rm ex}^*\psi_1 .
\label{eq:egpe2}
\end{align}
Here $\psi_i=\sqrt{n_i}e^{i\varphi_i}$ is the order parameter of
component $i=1,2$, with all fields evaluated at $\mathbf r$.
The single-particle Hamiltonian is
$\hat H_0=-\hbar^2\nabla^2/(2M)+V_{\rm tr}(\mathbf r)$,
with atomic mass $M$ and harmonic confinement
$V_{\rm tr}(\mathbf r)=M\sum_{\nu=x,y,z}\omega_\nu^2r_\nu^2/2$.
Contact interactions are characterized by
$g_{\sigma\sigma'}=4\pi\hbar^2a_{\sigma\sigma'}/M$,
with inter- and intracomponent $s$-wave scattering lengths
$a_{\sigma\sigma'}$.

The density-density contribution of the dipole-dipole interaction to component $i$
is $(m_i/m_1)d^2\Phi_{\rm zz}$, with
\begin{equation}
\Phi_{\rm zz}(\mathbf r)=
\int d^3r'\,
V_{\rm dd}(\mathbf r-\mathbf r')
\left[
n_1(\mathbf r')
+\frac{m_2}{m_1}n_2(\mathbf r')
\right],
\label{eq:Phizz}
\end{equation}
where $V_{\rm dd}(\mathbf r)=(1-3z^2/r^2)/r^3$ for a magnetic
field along $z$, and $d^2=\mu_0\mu^2/(4\pi)$, with $\mu$ the
magnetic dipole moment of component 1 ($\mu\simeq10\mu_B$ for Dy,
with $\mu_B$ the Bohr magneton).

Nonlocal spin exchange in Eqs.~\eqref{eq:egpe1} and \eqref{eq:egpe2}
is described by
\begin{equation}
\Phi_{\rm ex}(\mathbf r)=
-\gamma
\int d^3r'\,
V_{\rm dd}(\mathbf r-\mathbf r')
\chi(\mathbf r'),
\label{eq:Phiex}
\end{equation}
where
\begin{equation}
\chi(\mathbf r)
=\psi_2^*(\mathbf r)\psi_1(\mathbf r)
=\sqrt{n_1(\mathbf r)n_2(\mathbf r)}
e^{i[\varphi_1(\mathbf r)-\varphi_2(\mathbf r)]}.
\label{eq:chi}
\end{equation}
The exchange coefficient $\gamma=[S(S+1)-m(m+1)]/(4m^2)$
yields $\gamma=1/16$ for $S=8$ and $m=-8$.
The sensitivity to the relative phase $\varphi=\varphi_1-\varphi_2$
is apparent from the exchange energy~\cite{SM},
\begin{equation}
-\gamma d^2\!\!
\iint \!d^3r\,d^3r'\,
V_{\rm dd}(\mathbf r-\mathbf r')
|\chi(\mathbf r)||\chi(\mathbf r')|
\cos[\varphi(\mathbf r)-\varphi(\mathbf r')].
\label{eq:Eex}
\end{equation}
Unlike conventional density-coupled mixtures, nonlocal exchange
couples the relative phase at distinct points while preserving
the $U(1)\times U(1)$ symmetry and hence both component populations.
It can thus induce spatial phase ordering without the explicit
relative-phase locking or population transfer associated with
Rabi coupling~\cite{Recati2022}.

Finally, $\mu_i^{\mathrm{LHY}}[n_1(\mathbf r),n_2(\mathbf r)]$ accounts
for quantum fluctuations within the local-density approximation.
In the Supplemental Material~\cite{SM}, we derive the
Lee-Huang-Yang (LHY) correction including exchange and show
that its modification is small for the parameters considered.
We therefore employ the LHY chemical potentials obtained
in the absence of exchange~\cite{Bisset2021}.



\paragraph{XY-spin spirals.--}
Figure~\ref{fig:1} shows the ground state for $N_1=N_2=15000$
and $\omega_{x,y,z}/2\pi=(30,60,30)\,\mathrm{Hz}$.
We take $a_{11}=136a_0$, $a_{22}=110a_0$, and $a_{12}=40a_0$,
the latter within the range inferred in Ref.~\cite{Lecomte2025}.
The mixture forms a dense, miscible, elongated droplet
[Fig.~\ref{fig:1}(b)].

The relative phase winds along the polarization axis $z$,
with negligible transverse variation [Fig.~\ref{fig:1}(c)].
Throughout most of the droplet [Fig.~\ref{fig:1}(d)],
\begin{equation}
\varphi(\mathbf r)\simeq\varphi_0+\alpha z.
\label{eq:spiralphase}
\end{equation}
This winding is readily interpreted in the pseudospin
representation~\cite{Li2015Feb},
\begin{equation}
S^x=|\chi|\cos\varphi,\quad
S^y=|\chi|\sin\varphi,\quad
S^z=\frac{n_2-n_1}{2}.
\end{equation}
The nearly uniform bulk composition $A=n_1/(n_1+n_2)$
[Fig.~\ref{fig:1}(a)] implies an approximately constant $S^z/n$,
while the transverse spin rotates continuously along $z$,
forming an XY-spin spiral with wave vector $\alpha$.
Axial reflection $z\to-z$ interchanges the two degenerate
spirals $\alpha=\pm|\alpha|$ of opposite handedness.
The ground state thus spontaneously breaks axial reflection symmetry.




\paragraph{Estimation of the spiral wave vector.--}
To explain the spiral and estimate $|\alpha|$, we exploit the
separation between the energy scales governing the density and
relative-phase profiles~\cite{SM}. For the elongated droplet,
we approximate
$\psi_\perp(x,y)=e^{-(x^2+y^2)/(2l_\perp^2)}/(\sqrt{\pi}l_\perp)$
and write
$\psi_\sigma(\mathbf r)=\psi_\perp(x,y)
\sqrt{n_\sigma^{\rm 1D}(z)}e^{is_\sigma\varphi(z)/2}$,
with $s_1=1$ and $s_2=-1$.
Fixing the numerical density profiles, we retain only the
phase-gradient kinetic and nonlocal exchange energies,
integrating out the transverse degrees of freedom.

Motivated by the numerical results, we set $\varphi(z)=\alpha z$
and approximate the composition $A(z)=n_1^{\rm 1D}(z)/n^{\rm 1D}(z)$
and total linear density $n^{\rm 1D}=n_1^{\rm 1D}+n_2^{\rm 1D}$
by their averages $\overline A$ and $\overline{n^{\rm 1D}}$. For $\gamma=1/16$, 
the phase-dependent energy per particle is then
$\epsilon\simeq\epsilon_{\rm K}+\epsilon_{\rm ex}$~\cite{SM},
with $\epsilon_{\rm K}=\hbar^2\Lambda^2/(8Ml_\perp^2)$ and
\begin{equation}
\epsilon_{\rm ex} =
\frac{3\hbar^2\eta}{8Ml_\perp^2}
\left[
1-\frac{1}{2}\Lambda^2
e^{\Lambda^2/2}E_1(\Lambda^2/2)
\right],
\label{eq:spiral_energy}
\end{equation}
where $E_1$ is the exponential integral,
$\Lambda=|\alpha|l_\perp$, and
$\eta=\overline A(1-\overline A)a_{\rm dd}\overline{n^{\rm 1D}}$,
with $d^2=3\hbar^2a_{\rm dd}/M$.



\begin{figure}[t!]
\centering
\includegraphics[width=0.9\columnwidth]{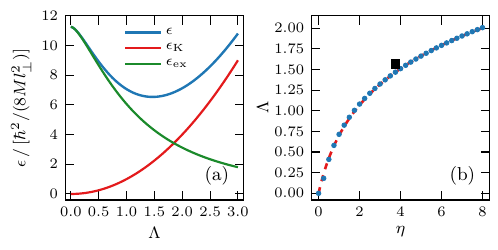}
\caption{(a) Phase-dependent energy per particle $\epsilon$ (blue), in units of $\hbar^2/(8Ml_\perp^2)$, versus $\Lambda=|\alpha|l_\perp$ for $\eta=3.75$ (corresponding to Fig.~\ref{fig:1}), with kinetic ($\epsilon_{\mathrm{K}}$, red) and exchange ($\epsilon_{\mathrm{ex}}$, green) contributions. (b) Optimal spiral wave vector $\Lambda$ versus $\eta$ (blue circles) and fit $\Lambda\simeq c_1\ln(1+c_2\eta)$ (dashed red), with $c_1\simeq0.8$ and $c_2\simeq1.4$. The filled black square marks the result from Fig.~\ref{fig:1}(d).}
\label{fig:2}
\end{figure}


The kinetic energy favors $\alpha=0$, whereas exchange favors
increasing $|\alpha|$, producing two degenerate minima at
$\alpha=\pm|\alpha|$ [Fig.~\ref{fig:2}(a)].
Minimization yields $\Lambda$ as a function of $\eta$
[Fig.~\ref{fig:2}(b)]. For Fig.~\ref{fig:1},
$l_\perp\simeq0.5\,\mu\mathrm{m}$,
$\overline{n^{\mathrm{1D}}}\simeq2.2\times10^9\,\mathrm{m}^{-1}$
and $\overline A\simeq0.47$ give $\eta\simeq3.75$ and
$|\alpha|\simeq0.93\pi\,\mathrm{rad}\,\mu\mathrm{m}^{-1}$,
in good agreement with the eGPE result
$|\alpha|\simeq\pi\,\mathrm{rad}\,\mu\mathrm{m}^{-1}$
[filled square in Fig.~\ref{fig:2}(b)].

At small $\Lambda$, the negative exchange contribution
proportional to $\eta\Lambda^2\ln\Lambda^{-1}$ implies an
exponentially small wave vector $\Lambda\sim e^{-1/(3\eta)}$ at weak exchange in the
axially infinite limit. The finite axial extent cuts off
this logarithmic contribution, so that observable spiral
order requires sufficiently large densities.


\paragraph{Multi-droplet solutions.--}
Nonlocal exchange couples spirals in spatially separated droplets
even with negligible density overlap. For identical droplets,
equal-handed spirals can align their transverse spin patterns,
whereas opposite phase windings reduce the coupling.
Exchange thus favors a common chirality and locks the
relative-phase offsets across the array. The locking energy
decreases with droplet separation, allowing configurations
with opposite-chirality domains to remain close in energy
(see Supplemental Material~\cite{SM}).



\begin{figure*}[t!]
\centering
\includegraphics[width=0.85\textwidth]{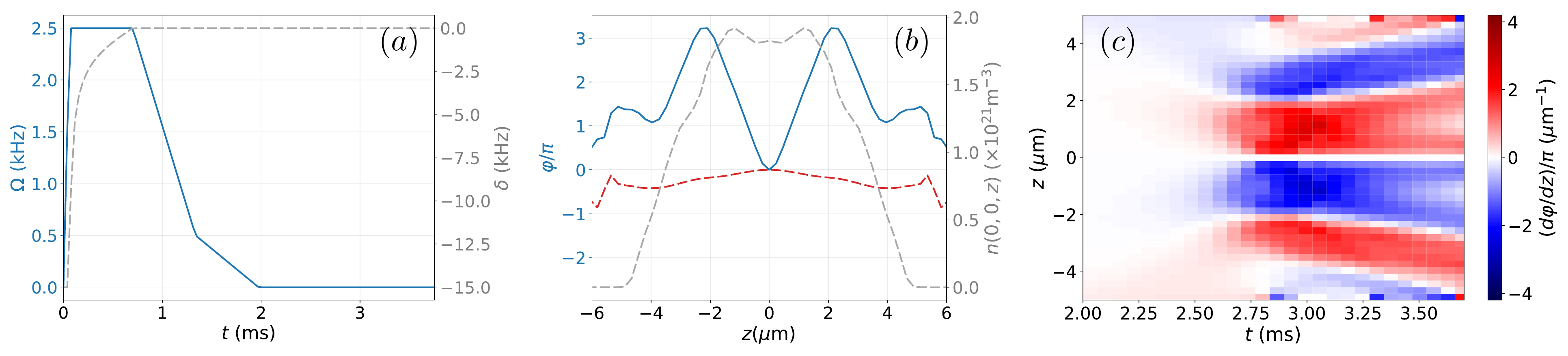}
\caption{Dynamical generation of chiral spiral domains.
(a) Rabi coupling $\Omega(t)$ (solid blue) and detuning
$\delta(t)$ (dashed gray).
(b) Relative phase at $t=3.2\,$ms with (solid blue)
and without (dashed red) exchange, and total density (dashed gray).
(c) Evolution of the local phase gradient $\partial_z\varphi$. Plateaus of opposite
sign in (c) identify domains of opposite chirality.
Initially, $N=30000$ $^{162}$Dy atoms are confined in a trap
with $\omega_{x,y,z}/2\pi=(250,250,100)\,$Hz.}
\label{fig:3}
\end{figure*}




\begin{figure}[t!]
\centering
\includegraphics[width=0.85\columnwidth]{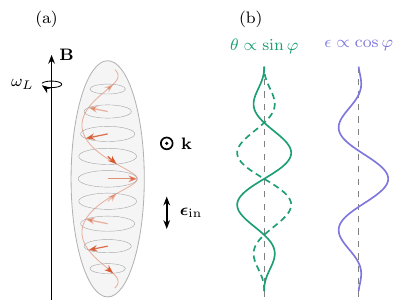}
\caption{Dispersive detection of the spin spiral.
(a) Elongated $m=-8,-7$ ground-state density along $\mathbf B$,
with discs representing cloud slices and arrows the local
transverse spin. A far-detuned probe propagating along $\mathbf k$
and polarized along $\mathbf B$ acquires a rotation
$\theta\propto\sin\varphi$ and an ellipticity
$\epsilon\propto\cos\varphi$ from spin components parallel
and perpendicular to $\mathbf k$, respectively.
(b) Column-integrated $\theta$ and $\epsilon$ versus $z$
for right- (solid) and left-handed (dashed) spirals.}
\label{fig:detection}
\end{figure}



\paragraph{Dynamical realization of the XY-spin spiral.--}
Although strongly suppressed, residual dipolar relaxation makes
equilibrium preparation impractical. For the $m=-8,-7$
Dy mixture of Ref.~\cite{Lecomte2025}, the minimum measured
two-body loss coefficients are
$L_{12}\simeq2.6\times10^{-19}\,\mathrm{m}^3/\mathrm{s}$
for mixed collisions and
$L_{22}\simeq3.0\times10^{-19}\,\mathrm{m}^3/\mathrm{s}$
for collisions between two condensed $m=-7$ atoms.
The measured $L_{12}$ is likely overestimated~\cite{Lecomte2025},
making our simulated losses conservative. 
We include relaxation by adding
$-i\hbar L_{12}n_2\psi_1/2$ and
$-i\hbar(L_{12}n_1+L_{22}n_2)\psi_2/2$
to the right-hand sides of Eqs.~\eqref{eq:egpe1}
and~\eqref{eq:egpe2}, respectively.

For a locally balanced mixture, $n_1\simeq n_2\simeq n/2$,
the instantaneous decay times of $n$ and $|\chi|$ due to
relaxation coincide,
$T_{\mathrm{loss}}=4/[(2L_{12}+L_{22})n]\simeq5\,\mathrm{ms}$
at $n\simeq10^{21}\,\mathrm{m}^{-3}$.
The characteristic axial exchange time $T_{\mathrm{ex}}\sim[6\gamma\hbar a_{\mathrm{dd}}n/M]^{-1}\simeq1\,\mathrm{ms}$ is significantly shorter than $T_{\mathrm{loss}}$, suggesting that spiral order can develop before relaxation destroys the mixture.

Figure~\ref{fig:3} confirms this expectation. We start from a
$^{162}$Dy condensate in the stable maximally stretched state
$m=-8$, confined in an elongated trap with
$\omega_{x,y,z}/2\pi=(250,250,100)\,\mathrm{Hz}$%
~\footnote{Tighter confinement helps reduce density excitations.}.
A time-dependent Rabi coupling $\Omega(t)$ and detuning $\delta(t)$~[Fig.~\ref{fig:3}~(a)]
populate the adjacent $m=-7$ state, forming the mixture within
$0.7\,$ms while pinning the relative phase.
As $\Omega$ decreases, phase locking weakens, allowing nonlocal
exchange to drive the phase dynamics. The coupling is switched
off at $t\simeq2\,$ms (see Supplemental Material~\cite{SM}),
leaving an approximately balanced mixture evolving freely
under dipolar interactions and residual relaxation.

Figure~\ref{fig:3}(b) shows the relative phase at $t=3.2\,$ms,
when approximately half of the initial $N=3\times10^4$ atoms
remain. Despite density oscillations induced by population
transfer and losses, the axial phase gradient develops extended
plateaus [Fig.~\ref{fig:3}(c)], revealing spiral domains with
well-defined wave vectors within the available lifetime%
~\footnote{Our numerical evolution preserves axial reflection
symmetry; experimental imperfections may lead to asymmetric
domain formation.}.
Repeating the protocol with $\Phi_{\rm ex}=0$ yields no spiral
domains [dashed red curve in Fig.~\ref{fig:3}(b)], confirming
their exchange-driven origin.



\paragraph{Experimental detection.--}
The spiral can be imaged in situ by dispersive imaging, as
employed for dipolar droplets and supersolids~\cite{Kadau2016,Ferrier2018,Sohmen2021}.
We consider a far-detuned probe propagating along $y$ and
polarized along $\mathbf B$. The atomic response is governed
by the polarizability tensor~\cite{Deutsch2010,Vatre2026}.
While pure Zeeman states only impart a phase shift, coherence
between $\ket{-8}$ and $\ket{-7}$ couples the probe to the
orthogonal polarization (Fig.~\ref{fig:detection}).
The vector polarizability, proportional to
$\langle\hat J_y \rangle=4|\chi|\sin\varphi$, induces polarization
rotation, whereas the rank-2 tensor contribution, proportional
to $\langle\{\hat J_x,\hat J_z\}\rangle=-60|\chi|\cos\varphi$,
induces ellipticity.
Both signals vanish for an incoherent mixture and survive
column integration owing to the nearly uniform transverse phase.
Simultaneous measurement of rotation and ellipticity using
two polarization-analysis channels reconstructs $\varphi(z)$
and hence the chirality of each domain.
Since $\varphi$ precesses at the Larmor frequency, probe
pulses must be short compared with $2\pi/\omega_L$ and may
be strobed at $\omega_L$ to accumulate signal.
For the parameters of Fig.~\ref{fig:1} and a detuning of
$40\Gamma$ from the Dy 421-nm line, both signals are of order
$0.1\,$rad, within reach of current dispersive imaging.



\paragraph{Conclusions.--}
Nonlocal dipolar exchange in dense binary mixtures of adjacent
Zeeman states drives spontaneous chiral XY-spin spirals,
characterized by a finite-wave-vector winding of the relative
phase with two degenerate chiralities. Quantum droplets provide
a natural realization, but the mechanism extends to dense
elongated condensates.
Crucially, a Rabi protocol starting from a stable maximally
stretched condensate generates well-defined chiral domains
within the finite lifetime imposed by residual relaxation,
while a substantial fraction of the atoms remains.
Our results thus establish an experimentally realistic route
to spontaneous chiral spin order and chiral domain-wall dynamics in binary dipolar superfluids
and supersolids.


\acknowledgments
We acknowledge the support of the Deutsche Forschungsgemeinschaft (DFG, German Research Foundation) -- Project-ID 274200144 -- SFB 1227 DQ-mat within the project A04, and under Germany's Excellence Strategy -- EXC-2123 Quantum-Frontiers -- 390837967. We also acknowledge the support of the Agence Nationale de la Recherche (ANR) under projects ANR-20-CE30-0024 and ANR-24-CE30-7961.

\paragraph{AI Statement.–} ChatGPT (OpenAI) has been used to improve the writing and check some analytical derivations. Any AI-generated content has been verified by the authors, who take full responsibility for it.

\bibliography{ref}




\setcounter{equation}{0}
\setcounter{figure}{0}
\renewcommand{\theequation}{S\arabic{equation}}
\renewcommand{\thefigure}{S\arabic{figure}}
\renewcommand{\theHequation}{S\arabic{equation}}
\renewcommand{\theHfigure}{S\arabic{figure}}

\clearpage

\onecolumngrid

\section{Supplemental Material}

In this Supplemental Material, we provide details on the dipolar Hamiltonian and the nonlocal exchange interaction, the Lee-Huang-Yang~(LHY) correction in the presence of exchange, the determination of the spiral wave vector, the Rabi preparation protocol, and inter-droplet locking of the relative phase.



\subsection{Full Hamiltonian}

The dipole-dipole interaction between two bosons with 
magnetic moments $g_{\rm F}\mu_{\rm B}\hat{\bm S}_{1,2}$ placed 
at a relative distance $\bf r$ is
\begin{align}
\hat H_{dd} = \frac{\mu_0 (\mu_B g_F)^2}{4\pi r^3} \left ( \hat T_{\rm E}+\hat T_{\rm R;1}+\hat T_{\rm R;2} \right ),  
\end{align}
where the elastic term 
\begin{align}
    \hat T_E &\equiv  
  \left ( 1-3\frac{z^2}{r^2} \right ) \left [ \hat S_1^z \hat S_2^z -\frac{1}{4} 
  \left ( \hat S_1^+ \hat S_2^- + \hat S_1^- \hat S_2^+ \right ) \right ],
\end{align}
conserves the total magnetization $\hat S_1^z+\hat S_2^z$, whereas the dipolar relaxation terms:
\begin{eqnarray}
  \hat T_{R;1} &\equiv&   -\frac{3}{2}\frac{(x-iy)z}{r^2} \left ( \hat S_1^+ \hat S_2^z + \hat S_1^z \hat S_2^+\right ) 
  -\frac{3}{2}\frac{(x+iy)z}{r^2} \left ( \hat S_1^- \hat S_2^z + \hat S_1^z \hat S_2^-\right ),  \\
  \hat T_{R;2} &\equiv&  -\frac{3}{4}\frac{(x-iy)^2}{r^2}  \hat S_1^+ \hat S_2^+ 
  -\frac{3}{4}\frac{(x+iy)^2}{r^2}  \hat S_1^- \hat S_2^-.
  \end{eqnarray}
violate the magnetization by $\pm 1$ and $\pm 2$, respectively, transferring spin into orbital angular momentum or vice versa. They originate from the anisotropy of the dipolar interactions, which results in an intrinsic spin-orbit coupling. Dipolar relaxation results in atom loss, leading to the terms $L_{12}$ and $L_{22}$ discussed in the main text.

For the case considered in the main text~($m_1=-8$, $m_2=-7$), 
$\hat S^+ \ket{m_1} = 4 \ket{m_2}$, and we may write 
$\hat S^+(\bm r) = 4 \hat\psi_{2}^\dagger(\bm r) \hat\psi_{1}(\bm r)$ and $\hat S^-(\bm r) = 4 \hat\psi_{1}^\dagger(\bm r) \hat\psi_{2}(\bm r)$. The magnetization along $z$ is then
$\hat S^z(\bm r) = -8 \hat\psi_{1}^\dagger(\bm r) \hat\psi_{1}(\bm r) -7 \hat\psi_{2}^\dagger(\bm r) \hat\psi_{2}(\bm r)$.
Introducing the mean-fields $\psi_{1,2}(\bm r)=\langle \hat\psi_{1,2}(\bm r)\rangle$, and 
letting $d^2=\mu_0 (8\mu_B g_F )^2/4\pi$,  the elastic interaction part originating from $\hat T_{\rm E}$ takes the form:
\begin{align}
H_{\rm E} =& \frac{d^2}{2}\int d\bm r  \int d \bm r'  V_{dd}(\bm r-\bm r') 
\left [ |\psi_{-8}(\bm r)|^2 + \frac{7}{8} |\psi_{-7}(\bm r)|^2 \right]
\left [ |\psi_{-8}(\bm r')|^2 + \frac{7}{8} |\psi_{-7}(\bm r')|^2 \right]
\nonumber \\
-& 
\frac{d^2}{16}\int d\bm r \int d\bm r' V_{dd}(\bm r-\bm r') 
 \psi_{-8}(\bm r)^* \psi_{-7}(\bm r) \psi_{-7}(\bm r')^* \psi_{-8}(\bm r'),    
\end{align}
with 
$V_{\rm dd}(\bm r) = \frac{1}{r^3}\left ( 1-3\cos^2\theta \right )$. 
Including the single particle and contact interaction terms, and neglecting the dipolar relaxation terms, we obtain the total Hamiltonian:
\begin{align}
    H &= 
\int d\bm r \sum_{\sigma=1,2} \psi_\sigma(\bm r)^* \left [ -\frac{\hbar^2\nabla^2}{2M} + V_{\rm tr}(\bm r ) \right ] \psi_\sigma(\bm r) + \frac{1}{2}\int d\bm r \sum_{\sigma,\sigma'=1,2} g_{\sigma\sigma'} |\psi_\sigma(\bm r)|^2 |\psi_{\sigma'}(\bm r)|^2
\nonumber \\
&+ \frac{d^2}{2}\int d\bm r \int d\bm r' V_{\rm dd}(\bm r-\bm r') 
\left [ |\psi_1(\bm r)|^2 + \frac{7}{8} |\psi_2(\bm r)|^2 \right]
\left [ |\psi_1(\bm r ')|^2 + \frac{7}{8} |\psi_2(\bm r')|^2 \right]
\nonumber \\
&-
\frac{d^2}{16}\int d\bm r \int d\bm r' V_{\rm dd}(\bm r-\bm r') 
 \psi_1(\bm r)^* \psi_2(\bm r) \psi_2(\bm r')^* \psi_1(\bm r').
\end{align}
Including the LHY correction~(see next section), and from $i\hbar\partial_t\psi_\sigma({\bf r})=\frac{\delta H}{\delta \psi_\sigma^*({\bf r})}$ we obtain the coupled GP equations (1) and (2) of the main text.



\subsection{LHY correction}

In this section, we derive the LHY correction for the mixture in the presence of dipolar exchange. Let us assume a homogeneous mixture with 
densities $n_1$ and $n_2$.
We
first determine the Bogoliubov spectrum of elementary excitations by introducing
an operator that annihilates the Bogoliubov quasiparticle: 
$\hat \beta_{\bf q} = u_{\bf q} \hat a_{1,{\bf q}} + \tilde u_{\bf q} \hat a_{2,{\bf q}} 
- v_{\bf q} \hat a_{1,-{\bf q}}^\dagger - \tilde v_{\bf q} \hat a_{2,-{\bf q}}^\dagger $, with $\hat a_{\sigma,{\bf q}}^\dagger$ the creation operator of a boson of component $\sigma$ with momentum $\mathbf q$. 
Let 
$\vec U_{\bf q} \equiv
 \begin{pmatrix}
u_{\bf q} \\
\tilde u_{\bf q}
\end{pmatrix}
$, and 
$\vec V_{\bf q} \equiv
 \begin{pmatrix}
v_{\bf q} \\
\tilde v_{\bf q} 
\end{pmatrix}$. 
They satisfy the Bogoliubov equations:
\begin{align}
    \xi\mqty( \vec U_{\bf q}
    \\ \vec V_{\bf q} 
    )
    =&\mqty( \hat A & \hat B\\ -\hat B & -\hat A )
    \mqty( \vec U_{\bf q}
    \\ \vec V_{\bf q} 
    )
\end{align}
with $\hat A = \epsilon(q) \mathbb{I} + \hat A_0$, and
\begin{align}
    \hat A_0=&
    \mqty(n_{1}\tilde U_{11}({\bf q}) - n_{2} J({\bf q}) & \sqrt{n_{1}n_{2}}\, \tilde U_{12}({\bf q})
    \\
\sqrt{n_{1}n_{2}}\, \tilde U_{12}({\bf q}) & n_{2}\tilde U_{22}({\bf q}) - n_{1} J({\bf q})
),
\\
    \hat B=&\mqty(
    n_{1} \tilde U_{11}({\bf q}) & \sqrt{n_{1}n_{2}} \qty(\tilde U_{12}({\bf q})-J({\bf q}) )
    \\
\sqrt{n_{1}n_{2}} \qty(\tilde U_{12}({\bf q})-J({\bf q}) ) & n_{2} \tilde U_{22}({\bf q})
    )
\end{align}
with 
\begin{eqnarray}
\epsilon(q)&\equiv& \frac{\hbar^2q^2}{2M}, \\
\tilde U_{\sigma\sigma'}(\theta_q) &\equiv& g_{\sigma\sigma'} + d^2 \frac{m_\sigma m_{\sigma\,'}}{m_1^2} \tilde V_{dd}(\theta_q), \\
J(\vec q) &\equiv& \gamma d^2\tilde V_{dd}(\theta_q), \\
\tilde V_{\rm dd}(\theta_q)&\equiv&\frac{4\pi}{3}(3\cos^2\theta_q-1),
\end{eqnarray}
with $\gamma=1/16$ for the mixture considered in the main text. 
Introducing $\hat\psi^{(\pm)}=\bm U\pm \bm V$, it is possible to rewrite the Bogoliubov equation in a form of 
$\xi^2\hat\psi^{(\pm)}
=(\hat A\mp \hat B)(\hat A\pm \hat B)
\hat\psi^{(\pm)}
$. Therefore, the squared Bogoliubov eigenenergies $\xi_\pm^2$ are the eigenvalues of $\hat M = (\hat A + \hat B)(\hat A - \hat B)$~\cite{Hutchinson1997Mar}:
\begin{equation}
\xi_\pm^2 = \frac{1}{2} \left [\mathrm{Tr}(\hat M) \pm \sqrt{\left ( \mathrm{Tr}(\hat M)\right)^2 - 4\mathrm{det}(\hat M)} \right ].
\end{equation}
The LHY correction may then be determined from the general expression:
\begin{align}
    \frac{E_{\rm LHY}}{V}=&\frac{1}{2}\int \frac{d^3q}{(2\pi)^3} \left [
\xi_+({\bf q}) + \xi_-({\bf q}) - 2\epsilon(q) - \mathrm{Tr}(\hat A_0) + \frac{1}{2\epsilon(q)}\mathrm{Tr}(\hat B^2)
\right],\notag\\
\equiv&\left (\frac{4\pi}{3} nd^2 \right )^{5/2} \left ( \frac{M}{\hbar^2} \right )^{3/2} \frac{1}{(2\pi)^2}{\cal F}.
\end{align}
Rescaling energies by $E_0 = \frac{4\pi}{3}nd^2$ and momenta by $\sqrt{ME_0/\hbar^2}$ (so that $\varepsilon_q/E_0 = \bar q^2/2$) and setting $u=\cos\theta_q$, the dimensionless integral $\mathcal{F}$ takes the form
\begin{equation}
\mathcal{F} = \int_0^\infty d\bar q\,\bar q^2 \int_0^1 du
\left[\bar\xi_+(\bar q,u) + \bar\xi_-(\bar q,u) - \bar q^2 - \alpha_{\mathrm{LHY}}(u) + \frac{\beta_{\mathrm{LHY}}(u)}{\bar q^2}\right],
\end{equation}
with $\bar\xi_\pm = \xi_\pm/E_0$ and
\begin{eqnarray}
\alpha(u) &=& P_1 \left (\tilde U_{11}(u)-J(u) \right)+ P_{2} \left (\tilde U_{22}(u)-J(u) \right), \\
\beta(u) &=& (P_{1} \tilde U_{11}(u))^2 + (P_{2} \tilde U_{22}(u))^2 
+ 2 P_{1} P_{2} (\tilde U_{12}(u) - J(u))^2,
\end{eqnarray}
where $P_\sigma \equiv n_\sigma/n$, 
$J(u)= \gamma f(u)$, and $\tilde U_{\sigma\sigma'}(u) = \frac{a_{\sigma\sigma'}}{a_{\rm dd}} 
+ \frac{m_\sigma m_{\sigma\,'}}{m_1^2}f(u)$, with $f(u)=3u^2-1$.

\begin{figure*} [h!]
\begin{center}
\includegraphics[width=0.5\columnwidth]{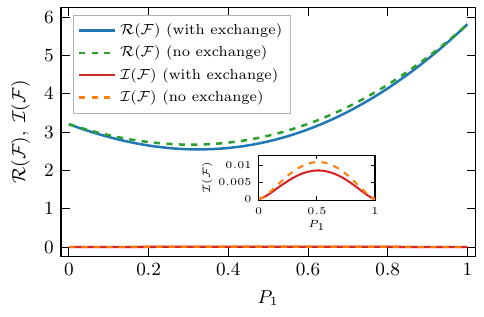}
\caption{Real and imaginary parts of $\mathcal{F}(P_1)$ as a function of the fraction $P_1 = n_1/n$ in component $1$ for the $^{162}\mathrm{Dy}$ mixture considered in the main text ($a_{11}=136a_0$, $a_{22}=110a_0$, $a_{12}=40a_0$, $a_{\mathrm{dd}}=131a_0$), with~(solid curves) and without~(dashed curves) spin exchange. The inset zooms into the imaginary part $\mathcal{I}(\mathcal{F})$, which remains below $0.4\%$ of $\mathcal{R}(\mathcal{F})$ throughout.}
 \label{fig:S1}
\end{center}
\end{figure*}

In Fig.~\ref{fig:S1}, we depict the real and imaginary parts, $\mathcal{R}(\mathcal{F})$ and $\mathcal{I}(\mathcal{F})$, with and without spin exchange for the $^{162}\mathrm{Dy}$ scattering lengths used in the main text ($a_{11}=136a_0$, $a_{22}=110a_0$, $a_{12}=40a_0$, $a_{\mathrm{dd}}=131a_0$). The exchange modification to $\mathcal{R}(\mathcal{F})$ remains small ($\lesssim 5\%$ across all compositions $P_1$), while the imaginary part stays below $0.4\%$ of the real part and is neglected following the usual procedure~\cite{Bisset2021}. 
Since the correction is small, we evaluate the LHY term in the numerical calculations without exchange. Finally, the chemical potentials $\mu_\sigma^{\rm LHY} = \frac{\partial}{\partial n_\sigma}\left ( \frac{E_{\mathrm{LHY}}}{V} \right )$ are placed in local density approximation into the extended Gross-Pitaevskii equations.



\subsection{Determination of the spiral wave vector}

As in the main text, we approximate the transverse wave function by
$\psi_\perp(x,y)=e^{-(x^2+y^2)/(2l_\perp^2)}/(\sqrt{\pi}l_\perp)$ and write
$\psi_\sigma(\mathbf r)=\psi_\perp(x,y)\sqrt{n_\sigma^{\rm 1D}(z)}e^{i\epsilon_\sigma\varphi(z)/2}$, with $\epsilon_1=1$ and $\epsilon_2=-1$. Keeping the density profiles fixed, the phase-gradient contribution to the kinetic energy is
\begin{equation}
E_{\rm K}=\frac{\hbar^2}{8M}\int dz\,n^{\rm 1D}(z)\left[\partial_z\varphi(z)\right]^2,
\end{equation}
where $n^{\rm 1D}=n_1^{\rm 1D}+n_2^{\rm 1D}$. After integrating out the transverse directions, the exchange contribution is
\begin{equation}
E_{\rm ex}=-\frac{1}{16}\int dz\,dz'\,V_{\rm 1D}(z-z')
\sqrt{n_1^{\rm 1D}(z)n_2^{\rm 1D}(z)n_1^{\rm 1D}(z')n_2^{\rm 1D}(z')}\,
\cos[\varphi(z)-\varphi(z')],
\end{equation}
with $V_{\rm 1D}(z)=d^2 f(z/l_\perp)/(2l_\perp^3)$ and~\cite{Sinha2007}
\begin{equation}
f(u)=2|u|-\sqrt{2\pi}(1+u^2)e^{u^2/2}\operatorname{erfc}(|u|/\sqrt{2})
\end{equation}

Motivated by the numerical solution, we set $\varphi(z)=\alpha z$ and approximate $A(z)=n_1^{\rm 1D}(z)/n^{\rm 1D}(z)\simeq\overline A$ in the central region. The phase-dependent energy is then
\begin{align}
E\simeq{}&\frac{\hbar^2N\alpha^2}{8M}
-\frac{\overline A(1-\overline A)}{16}
\int dz\,dz'\,V_{\rm 1D}(z-z')
\cos[\alpha(z-z')]n^{\rm 1D}(z)n^{\rm 1D}(z').
\label{eq:EphaseSM}
\end{align}
Writing the second term in momentum space and using that the axial density is broad and nearly flat in the droplet center, so that its Fourier weight is concentrated near zero momentum, gives
\begin{equation}
\frac{E}{N}\simeq
\frac{\hbar^2\alpha^2}{8M}
-\frac{\overline A(1-\overline A)}{16}
\widetilde V_{\rm 1D}(\alpha)\,\overline{n^{\rm 1D}}.
\end{equation}
Since
$\widetilde V_{\rm 1D}(\alpha)=d^2l_\perp^{-2}\int_0^\infty du\,f(u)\cos(\Lambda u)$, with $\Lambda=|\alpha| l_\perp$, and $d^2=3\hbar^2a_{\rm dd}/M$, we obtain
\begin{equation}
\epsilon\simeq
\frac{\hbar^2}{8Ml_\perp^2}
\left[
\Lambda^2-\frac{3}{2}\eta
\int_0^\infty du\,f(u)\cos(\Lambda u)
\right],
\label{eq:spiral_energy_integral_SM}
\end{equation}
where $\eta=\overline A(1-\overline A)a_{\rm dd}\overline{n^{\rm 1D}}$. Finally,
\begin{equation}
\int_0^\infty du\,f(u)\cos(\Lambda u)
=-2+\Lambda^2e^{\Lambda^2/2}E_1(\Lambda^2/2),
\end{equation}
which yields the exchange energy written in the main text.



\subsection{Rabi protocol}

The protocol used in the main text consists of four stages. 
We use the rotating-frame convention $H_{\rm drive}=\frac{\hbar}{2}\bigl(\delta\sigma_z+\Omega\sigma_x\bigr)$ in the ordered basis $(|m_1=-8\rangle,|m_2=-7\rangle)$, with $\sigma_z=\operatorname{diag}(1,-1)$. We employ a spatially uniform coupling, which imprints no phase gradient on the binary mixture. We denote by $P_{-7}$ the population fraction in $|m_2=-7\rangle$.
\begin{itemize}
\item For $0<t<t_1$, the Rabi coupling is switched on at fixed large detuning,
\begin{align}
\Omega(t)&=\Omega_0\frac{t}{t_1}, & \delta(t)&=\delta_0,
\end{align}
with $\Omega_0=10\omega_x=2\pi\times2.5\,$kHz and $\delta_0=-6\Omega_0$.

\item For $t_1\le t<t_1+t_2$, the Rabi frequency is held fixed while the detuning is swept so that the target fraction $P_{-7}$ grows approximately linearly toward a balanced mixture,
\begin{align}
\Omega(t)&=\Omega_0, &
\delta(t)&=\Omega_0\frac{2P_{-7}(t)-1}{\sqrt{1-[2P_{-7}(t)-1]^2}},
\end{align}
where $P_{-7}(t)=P_{-7}^{(0)}+[1/2-P_{-7}^{(0)}]u$, $u=(t-t_1)/t_2$, and
$P_{-7}^{(0)}=\frac12\left[1+\delta_0/\sqrt{\delta_0^2+\Omega_0^2}\right]$.

\item For $t_1+t_2\le t<t_1+t_2+t_3$, the detuning is set to zero and the Rabi coupling is reduced to $0.2\Omega_0$,
\begin{align}
\Omega(t)&=\Omega_0\left[1-0.8\,\frac{t-t_1-t_2}{t_3}\right], &
\delta(t)&=0.
\end{align}

\item Finally, for $t_1+t_2+t_3\le t<t_1+t_2+t_3+t_4$, the remaining coupling is switched off more slowly to reduce nonadiabatic density excitations,
\begin{align}
\Omega(t)&=0.2\,\Omega_0\left[1-\frac{t-t_1-t_2-t_3}{t_4}\right], &
\delta(t)&=0.   
\end{align}
\end{itemize}
We use $t_1=64\,\mu$s and $t_2=t_3=t_4=0.64\,$ms. The protocol is deliberately simple and is not optimized; its purpose is to demonstrate that chiral spiral domains can form under realistic conditions before residual relaxation destroys the mixture.



\subsection{Inter-droplet phase locking}

In this section we detail how nonlocal dipolar exchange couples the relative condensate phases
of distinct droplets even when their density overlap is negligible.

Consider two identical droplets centered at
$\boldsymbol\rho_L=(-D/2,0)$ and
$\boldsymbol\rho_R=(D/2,0)$, where
$\boldsymbol\rho=(x,y)$.
We approximate their wave functions by
\begin{equation}
\psi_{\sigma,j}(\boldsymbol\rho,z)
=
\sqrt{P_\sigma n(z)n_\perp(\boldsymbol\rho-\boldsymbol\rho_j)}\,
\exp\!\left[\frac{i\epsilon_\sigma}{2}\varphi_j(z)
\right],
\label{eq:SM_droplet_modes}
\end{equation}
where $j=L,R$, $P_1=\overline A$,
$P_2=1-\overline A$, $\epsilon_1=1$, $\epsilon_2=-1$, and 
$n_\perp(\boldsymbol\rho)
=
\frac{1}{\pi l_\perp^2}
e^{-\rho^2/l_\perp^2}$. The relative phase in droplet $j$ is
$\varphi_j(z)=s_j|\alpha| z+\theta_j$, where 
$s_j=1$ or $-1$ specifies the handedness of the spiral, while $\Delta\theta=\theta_R-\theta_L$ is the 
inter-droplet phase offset.
The local spin coherence is:
\begin{equation}
\chi_j(\boldsymbol\rho,z)
\equiv
\psi_{2,j}^*(\boldsymbol\rho,z)
\psi_{1,j}(\boldsymbol\rho,z)
=
\sqrt{\overline A(1-\overline A)}\,
n(z)n_{\perp}(\boldsymbol\rho-\boldsymbol\rho_j)e^{i\varphi_j(z)}.
\label{eq:SM_droplet_coherence}
\end{equation}

For negligible spatial overlap, $\chi\simeq\chi_L+\chi_R$, and the inter-droplet exchange energy is 
\begin{equation}
E_{LR}
=
-2\gamma d^2
\operatorname{Re}
\int d^3r\,d^3r'\,
V_{\rm dd}(\mathbf r-\mathbf r')
\chi_L^*(\mathbf r)\chi_R(\mathbf r'),
\label{eq:SM_cross_energy}
\end{equation}
with $\gamma=1/16$ for the mixture considered in the main text.
Integrating over the transverse coordinates, we introduce
\begin{equation}
K_D(\zeta)
=
\int d^2\rho\,d^2\rho'\,
n_{\perp}(\boldsymbol\rho-\boldsymbol\rho_L)
n_{\perp}(\boldsymbol\rho'-\boldsymbol\rho_R)
V_{\rm dd}(\boldsymbol\rho-\boldsymbol\rho',\zeta).
\label{eq:SM_axial_cross_kernel}
\end{equation}
Equation~\eqref{eq:SM_cross_energy} becomes
\begin{align}
E_{LR}
={}&
-2\gamma d^2\overline A(1-\overline A)
\operatorname{Re}
\int dz\,dz'\,
n(z)n(z')K_D(z-z')
e^{i[\varphi_R(z')-\varphi_L(z)]} 
\nonumber \\
={}&
-2\gamma d^2\overline A(1-\overline A)
\operatorname{Re}\!\left[
e^{i\Delta\theta}C_{s_Ls_R}
\right],
\label{eq:SM_cross_energy_axial}
\end{align}
where
\begin{equation}
C_{s_Ls_R}
=
\int\frac{dk}{2\pi}\,
\tilde {K}_D(k)
\widetilde n(k-s_R|\alpha|)
\widetilde n(k-s_L|\alpha|)^*,
\label{eq:SM_finite_profile_coupling}
\end{equation}
with $\tilde n$ the Fourier transform of $n(z)$, and 
\begin{equation}
\tilde {K}_D(k)
=
\frac{1}{3l_\perp^2}
\int_0^\infty du\,
\left(
\frac{3k^2l_\perp^2}{k^2l_\perp^2+u}-1
\right)
e^{-u/2}
J_0\!\left(\frac{D\sqrt u}{l_\perp}\right).
\label{eq:SM_Gaussian_cross_kernel}
\end{equation}
the Fourier transform of $K_D(z)$.
For well-separated droplets ($D\gg l_\perp$), the kernel approaches the point-line limit $\tilde K_D(k)\simeq 2k^2 K_0(|k|D) > 0$ for all $k\neq 0$ (where $K_0$ is the modified Bessel function), which is strictly positive and decays exponentially as $\sim e^{-|k|D}$ with droplet separation. Minimizing over the phase offset gives
\begin{equation}
\Delta\theta_{\rm min}=-\arg C_{s_Ls_R},
\qquad
E_{LR}^{\rm min}
=
-2\gamma d^2\overline A(1-\overline A)
|C_{s_Ls_R}|.
\label{eq:SM_phase_minimum}
\end{equation}
Thus a nonzero coupling fixes the relative orientation of the
transverse spin patterns. 

For equal handedness,
\begin{equation}
C_{++}
=
\int\frac{dk}{2\pi}\,
\tilde K_D(k)|\widetilde n(k-|\alpha|)|^2.
\label{eq:SM_same_handedness}
\end{equation}
For opposite handedness,
\begin{equation}
C_{+-}
=
\int\frac{dk}{2\pi}\,
\tilde K_D(k)
\widetilde n(k+|\alpha|)\widetilde n(k-|\alpha|)^*.
\label{eq:SM_opposite_handedness}
\end{equation}
The latter involves the overlap of spectra centered at
$k=-|\alpha|$ and $k=|\alpha|$. This overlap becomes very small for
sufficiently long droplets supporting many turns of the spiral. 
Because $\tilde K_D(k)>0$ around $k=|\alpha|$, we have $C_{++}>0$, so the exchange energy is minimized for equal handedness, $s_L=s_R$, and $\Delta\theta=0$. The spirals of the different droplets are hence locked by inter-droplet exchange.

Inter-droplet locking has been confirmed in our numerical simulations. For $N_1=N_2=45000$ atoms, $\omega_{x,y,z}/2\pi=(30,101,88)\,\mathrm{Hz}$, and the same scattering lengths as in the main text, the ground state of the mixture presents three almost equal non-overlapping droplets, denoted from left to right as $1$, $2$, and $3$. The droplets have a transverse width $l_\perp\simeq 0.6\,\mu\mathrm{m}$ and are separated by $D\simeq 4\,\mu\mathrm{m}$. Three configurations are found in our imaginary-time evolution calculations, all presenting the same $|\alpha|$: in (i) the droplets share the same handedness $s_1=s_2=s_3$; in (ii) $s_1=s_2=-s_3$ or $s_2=s_3=-s_1$; and in (iii) $s_1=s_3=-s_2$. Denoting the energy per particle of these configurations by $E_{(i)}$, $E_{(ii)}$, and $E_{(iii)}$, respectively, we obtain, as expected, $E_{(i)}<E_{(ii)}<E_{(iii)}$, with $(E_{(i)}-E_{(iii)})/h\simeq -0.1\,\mathrm{Hz}$ and $(E_{(ii)}-E_{(iii)})/h\simeq -0.025\,\mathrm{Hz}$.

\end{document}